\RequirePackage[T1]{fontenc}
\documentclass[letterpaper,journal]{IEEEtran}

\usepackage{mathtools,amssymb}
\usepackage{cite}
\usepackage{graphicx}
\usepackage{stfloats}
\graphicspath{{figures/}{Figs/}{./}}
\usepackage[caption=false,font=normalsize,labelfont=sf,textfont=sf]{subfig}

\usepackage{array,booktabs,tabularx,multirow}
\usepackage{siunitx}

\usepackage{algorithmic}

\usepackage{textcomp,xcolor,verbatim}
\usepackage{url}
\usepackage[hidelinks]{hyperref}

\newcommand{\Eq}[1]{(\ref{#1})}

\newcommand{\bSigma}{{\boldsymbol{\Sigma}}}

\newcommand{\EQ}{\begin{equation}}
\newcommand{\EN}{\end{equation}}
\newcommand{\ben}{\begin{enumerate}}
\newcommand{\een}{\end{enumerate}}

\newcommand{\vect}[1]{\boldsymbol{#1}}

\DeclareMathOperator*{\argmin}{arg\,min}

\newcommand{\Tabref}[1]{Table~\ref{#1}}
\newcommand{\Secref}[1]{Section~\ref{#1}}

\hypersetup{
  pdftitle={mmGhost: Geometry-Guided Statistical Inference for Ghost Suppression and Reflector Mapping via Collaborative mmWave Radar},
  pdfauthor={Anirban Banik and Upamanyu Madhow}
}

\begin{document}
\AddToHookNext{shipout/foreground}{%
  \put(0,-25){\makebox[\paperwidth][c]{\normalfont\footnotesize\itshape
    This work has been submitted to the IEEE for possible publication.}}%
  \put(0,-35){\makebox[\paperwidth][c]{\normalfont\footnotesize\itshape
    Copyright may be transferred without notice, after which this version may no longer be accessible.}}%
}
\setlength{\textfloatsep}{9pt plus 2pt minus 2pt}
\setlength{\dbltextfloatsep}{9pt plus 2pt minus 2pt}
\setlength{\floatsep}{8pt plus 2pt minus 2pt}
\setlength{\dblfloatsep}{8pt plus 2pt minus 2pt}
\setlength{\intextsep}{8pt plus 2pt minus 2pt}
\raggedbottom

\title{\textit{mmGhost}: Geometry-Guided Statistical Inference\\for Ghost Suppression and Reflector Mapping\\via Collaborative mmWave Radar}
\author{Anirban~Banik and Upamanyu~Madhow%
\thanks{This work was supported in part by the Center for Ubiquitous Connectivity (CUbiC), sponsored by Semiconductor Research Corporation (SRC) and Defense Advanced Research Projects Agency (DARPA) under the JUMP 2.0 program, and in part by the National Science Foundation under grant CNS2215646.}%
\thanks{Anirban Banik and Upamanyu Madhow are with the University of
California, Santa Barbara, CA, U.S.A.
(e-mail: \mbox{abanik@ucsb.edu}; \mbox{madhow@ucsb.edu}).}}

\maketitle

\begin{abstract}
We consider collaborative sensing using stationary monostatic millimeter wave (mmWave) radar nodes, exploiting the interdependence between estimating moving target states and learning the propagation environment. Multipath returns involving moving targets and stationary reflectors give rise to \emph{ghost} targets, but also contain information regarding reflector geometry. We present mmGhost, a geometry-guided framework for statistical inference that exploits spatial and temporal diversity to decompose the joint inference problem into stages, accommodating measurement uncertainty and incomplete observations without requiring resolution of all ambiguities at each stage. We use cross-view spatial consistency to provisionally identify targets and ghosts, and exploit planar velocity estimates from multi-view Doppler fusion to interpret individual multipath returns. We retain competing hypotheses for reflector geometry in each frame, exploiting reflector stationarity to resolve ambiguities across frames. The recovered reflector map is, in turn, used for further ghost suppression. Our evaluation focuses on indoor human sensing. In simulations with eight radar placements and up to three targets, despite errors in more than a quarter of the provisional target associations, the mean distance from reconstructed segments to the true walls in the common field of view is below 10~cm. Maps learned from separate runs enable further ghost suppression. Experiments at two indoor sites illustrate cleaner target trajectories after cross-view association and the utility of collaboration in exploiting incomplete multipath observations: in a three-radar experiment, we recover 11.65~m of wall compared with 6.35~m obtained by combining maps reconstructed independently by each radar.

\end{abstract}


\section{Introduction}
\label{sec:introduction}
\begin{figure}[!t]
\centering
\includegraphics[width=0.90\columnwidth]{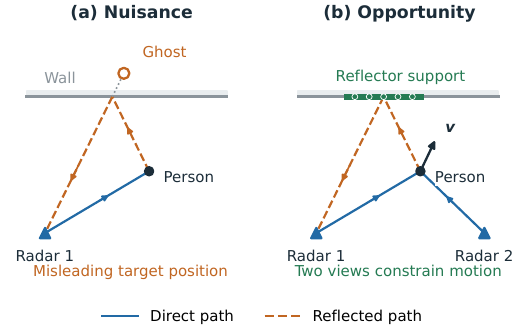}
\caption{Learning reflector geometry from observations of a moving target. (a) A multipath return, interpreted as a direct return, gives rise to a ghost. (b) Two direct views of the target provide estimates of its position and planar velocity, which we can use to interpret a multipath return at either radar. As the target moves, the inferred reflection points provide samples of the stationary reflector.}
\label{fig:multipath-nuisance-opportunity}
\end{figure}
\begin{figure*}[!t]
\centering
\includegraphics[width=\textwidth]{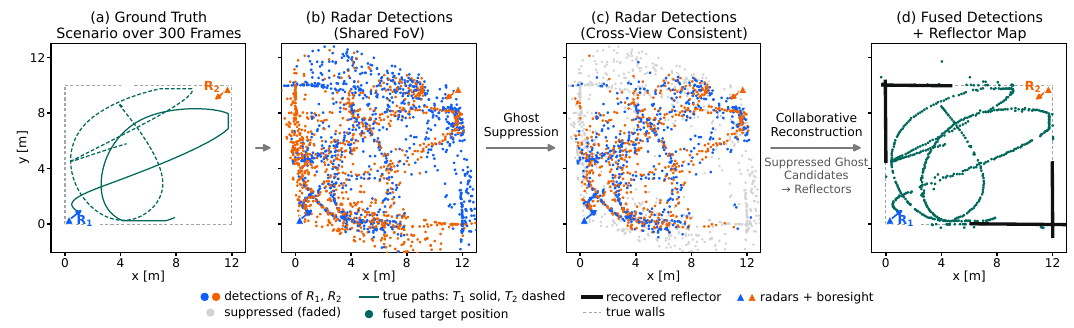}
\caption{mmGhost workflow, illustrated over 300 simulation frames: (a) ground truth; (b) mixed shared-FoV detections; (c) retained/suppressed detections; (d) fused positions and recovered reflectors (black; truth dashed). Walls are unknown to the method. Framewise outputs are accumulated; false alarms and, in (c)--(d), pairs involving them are omitted.}
\label{fig:framework-overview}
\end{figure*}

\IEEEPARstart{W}{e} consider collaborative sensing using a network of stationary monostatic millimeter wave (mmWave) radar nodes. Propagation paths involving moving targets and stationary reflectors can give rise to apparent moving targets, or ghosts, as illustrated in Fig.~\ref{fig:multipath-nuisance-opportunity}(a). Knowledge of the reflector geometry can aid in distinguishing real targets from  ghosts~\cite{chen2023,fengjoint}, but such knowledge may not be available when radars are deployed opportunistically. Conversely, geometric relationships between targets and their associated ghosts contain information regarding the reflectors. We present {\bf mmGhost,} a framework for exploiting multiple radar views to (1) suppress ghosts without prior knowledge of reflector geometry, (2) learn reflector geometry from hypothesized relationships between target and ghost detections, and (3) use the recovered geometry to enhance subsequent target inference.

Our performance evaluation focuses on indoor sensing of human targets, applications of which range from occupancy sensing to activity monitoring and assisted living~\cite{hassan2026sensing}. Our basic building block is a pair of stationary monostatic radars with partially overlapping fields of view (FoVs), reporting detections in terms of range, spatial frequency and Doppler. To enable collaboration between opportunistically deployed nodes, our testbed~\cite{netradar2026} employs coarse self-synchronization at the frame level using standard protocols, and self-calibration of relative radar poses (locations and orientations) using observations of naturally occurring human motion~\cite{oracle,10942741,netradar2026}. We assume sufficiently accurate synchronization and pose estimates for collaborative inference, but no prior knowledge of the number of targets, their trajectories, or the reflector geometry.

\noindent
{\bf Technical Approach and Contributions:}
Joint estimation of target states, reflector geometry, and associations of measurements with targets and propagation paths is a formidable problem, given the combinatorial growth in the number of possible associations and the nonlinear geometric relationships coupling measurements across frames. Multiple radar views, however, enable us to obtain provisional estimates of target states without knowledge of reflector geometry, which can be used to interpret multipath returns. This provides the basis for a multi-stage approach in which we have the flexibility to decide which ambiguities to resolve at each stage, depending on the information needed for subsequent inference. We sketch below how this design freedom is exploited in our geometry-guided statistical inference framework to accommodate measurement uncertainty and incomplete observations.

\noindent
\emph{Exploiting spatial diversity for provisional target and ghost identification:}
Direct observations of a target by calibrated radars must be consistent with a common position across views, whereas the apparent positions of first-order ghosts (one bounce off a stationary reflector) generally depend on the observing radar. We develop a statistical criterion for cross-view association in the measurement domain that implicitly accounts for the dependence of Cartesian position uncertainty on range and bearing. However, second-order ghosts involving two reflections off the same planar reflector can also be consistent across views, while a real target may be missed in one view. We therefore treat matched detections as \emph{provisional} target references and retain unmatched detections in the common FoV as candidate ghosts for reflector mapping (Fig.~\ref{fig:framework-overview}).

\noindent
\emph{Collaborative reflector mapping via target motion:}
While specular reflection from large, smooth surfaces at mmWave frequencies limits what stationary radars can infer through direct illumination, the changing points of specular reflection as targets move provide samples of stationary reflectors~\cite{chen2023,fengjoint,parkmap}. With two non-collinear direct views, we can estimate both components of a target's planar velocity in a single frame~\cite{mmsnap}. We characterize the additional geometric constraints this provides for reflector mapping (Fig.~\ref{fig:multipath-nuisance-opportunity}(b)). For example, for a first-order reflected path whose last leg is from the target to the radar, knowledge of the target's nonzero planar velocity reduces a continuum of candidate reflection points to at most two, given ideal measurements and known target position and path type. For returns arriving from a reflector, velocity provides an additional consistency constraint. Guided by such insights, we jointly refine estimates of target state and reflector geometry for each hypothesized association of a ghost with a target and propagation path, enabling us to exploit individual multipath returns even when other returns involving the same target and reflector are not detected.

\noindent
\emph{Exploiting temporal diversity:}
To accommodate errors in provisional target identification and state estimation, as well as ambiguities inherent in multipath geometry, we retain competing interpretations of multipath returns in individual frames and exploit the stationarity of the reflectors. Since incorrect interpretations can also exhibit geometric consistency, we utilize the collective support for candidate reflectors in conjunction with the measurement fit for individual hypotheses to resolve ambiguities. For longer recordings, we also seek evidence for the recurrence of reflector geometry across separate time windows.

\noindent
\emph{Using the learned reflector geometry to enhance ghost suppression:}
Even a partial reflector map can enhance the interpretation of subsequent radar measurements beyond what is possible using cross-view consistency alone. For example, a second-order ghost at the mirror image of a target can be spatially consistent across radar views, but a mapped wall intersecting the apparent direct path provides evidence against the direct-path interpretation.

\noindent
\emph{Validation via simulations and experiments:} In simulations with eight radar placements and up to three targets, we show that our measurement-domain consistency criterion maintains approximately the same probability of accepting pairs of direct observations of the same target across a wide range of target distances and radar placements.  We evaluate separately the contributions of the second radar's spatial and Doppler measurements to reflector inference, demonstrating the benefits of full velocity information. Despite errors in more than a quarter of the provisional target associations, the mean distance from reconstructed segments to the true walls in the common FoV is less than 10~cm for each target count. With three targets, a map learned from a separate run increases the fraction of ghosts suppressed among detections tested for cross-view consistency  from 72.2\% to 84.5\%, while the fraction of correct target pairs recovered decreases only from 82.4\% to 81.8\%. Indoor experiments at two sites illustrate the emergence of cleaner target trajectories after ghost suppression and demonstrate the utility of collaboration in exploiting incomplete multipath observations, including the recovery of a portion of a wall missed altogether by our implementation of a single-radar approach with maps combined across radars.

\noindent
{\bf Organization:} Section~\ref{sec:related-work} discusses related work. Section~\ref{sec:framework} develops the geometric basis for inference and outlines the mmGhost framework. Sections~\ref{sec:provisional-target-and-ghost-identification} and~\ref{sec:collaborative-reflector-mapping} develop algorithms for provisional target and ghost identification
and collaborative reflector mapping, respectively, based on this framework. Sections~\ref{sec:simulation} and~\ref{sec:experiments} report
simulation and experimental results, followed by discussion and conclusions in Section~\ref{sec:discussion_conclusions}.

\section{Related Work}
\label{sec:related-work}

\noindent
\emph{Single-radar ghost recognition:} The concept of exploiting geometric relationships between
direct and multipath returns for ghost recognition is explored in several recent works. Feng et al.~\cite{feng2022} exploit linear patterns formed by direct, first-order and second-order returns in range--Doppler space, pooling measurements over short intervals. Park et al.~\cite{parkmit} combine velocity--angle and bi-angular processing, while Kim et al.~\cite{kim2025} exploit relationships between the departure and arrival angles of reciprocal first-order paths. Other approaches include template matching~\cite{yang2025} and learning pairwise detection relationships with an accumulated map~\cite{liulearn}. In our approach, we instead exploit the spatial consistency of direct-path observations across multiple views to provisionally distinguish targets from ghosts.

\noindent
\emph{Collaborative ghost suppression:} Pocoma Copa et al.~\cite{copa2020} exploit the view dependence of apparent ghost locations by associating detections across radars based on a weighted Euclidean distance in a common Cartesian coordinate system. In contrast, we employ a
statistical criterion in the measurement domain (i.e., in range and spatial frequency) that accounts for the dependence of Cartesian position uncertainty on range and bearing, enabling the use of a common threshold for testing spatial consistency across radar placements. Our design also accounts for a fundamental limitation of cross-view consistency: second-order reflections off the same wall can give rise to spatially consistent ghosts even with ideal measurements. Li et al.~\cite{limultiview} exploit view dependence to distinguish real and ghost target trajectories obtained via sequential filtering in through-wall radar imaging. In contrast, we exploit spatial diversity to provisionally distinguish targets from ghosts on a frame-by-frame basis, without requiring temporal association of detections. We exploit temporal diversity to learn the geometry of stationary reflectors, which in turn aids in distinguishing targets from ghosts.

\noindent
\emph{Multipath-based reflector mapping:} While mobile radars can exploit their own motion to map the
environment~\cite{radarize,millimap}, stationary radars can exploit target motion to learn the geometry of reflectors. Chen et al.~\cite{chen2023} construct a reflector map using a single moving person and subsequently use it for multiperson tracking. In contrast, we seek to learn reflector geometry from multiperson motion despite uncertainties in associating multipath returns with individual targets.

Feng et al.~\cite{fengjoint} jointly estimate target trajectories and wall parameters based on multipath recognition via~\cite{feng2022}. Park et al.~\cite{parkmap} exploit departure and arrival angle estimates to identify first-order reflected paths and infer reflection points, while RISE~\cite{rise} uses bi-angular processing to enhance the availability of multipath observations and learnt priors to complete fragmented layouts. Collaboration provides a different source of geometric information. Building on our earlier work on collaborative target state estimation~\cite{mmsnap}, we characterize and exploit the additional constraints provided by instantaneous estimates of both components of planar target velocity.  We are thereby able to interpret individual first- and same-wall second-order returns without requiring the detection of complete multipath families as in \cite{feng2022,fengjoint}, or separate estimates of departure and arrival angles as in \cite{parkmap,rise}. Thus, the benefits of collaboration extend beyond combining reflector maps obtained independently by multiple radars to enhancing the information that can be extracted from individual multipath returns.

\noindent
\emph{Joint target and environment inference:} The coupling between target states and reflector geometry in multipath measurements has motivated joint inference in a variety of settings. STAMP~\cite{stamp,stampdistributed} employs Bayesian inference with uncertain associations to jointly estimate moving target states and stationary multipath geometry. In radio SLAM, the master virtual anchor~\cite{mvaslam} represents common reflectors across propagation paths, with recent extensions to distributed MIMO systems~\cite{li2026adaptive}. Distributed through-wall radar~\cite{yao2025wall,yao2025layout} also exploits propagation geometry for target and wall inference, while Zhu et al.~\cite{zhu2026perception} use MIMO radar imaging to infer environmental geometry and subsequently localize NLOS targets.

A distinguishing feature of our approach is the use of spatial diversity to decompose the joint inference problem into stages. We obtain provisional estimates of target states without requiring knowledge of reflector geometry or temporal association of target detections, and use these estimates to generate competing hypotheses for reflector geometry. By exploiting the stationarity of the reflectors to accumulate evidence across frames, we seek to infer their geometry despite errors in provisional target associations and ambiguities in the interpretation of individual multipath returns. We then use the inferred reflector geometry for further ghost suppression, consistent with existing approaches that exploit environmental knowledge to aid target inference~\cite{chen2023,fengjoint,liulearn}.

\section{The mmGhost Framework}
\label{sec:framework}
\label{sec:multipath-geometry}

We first relate radar measurements to the target state and reflector
geometry, then consider the inverse problem and outline the resulting
inference strategy. For the inference tasks of interest here, it suffices to represent each person by a point target corresponding to the centroid of a cluster of radar detections. We restrict attention to planar motion and use half-wavelength spaced linear virtual arrays to obtain azimuth information, ignoring elevation.

\subsection{Forward Measurement Model}
\label{subsec:multipath_geometry-scene-and-radar-observations}
\label{subsec:multipath_geometry-direct-and-multipath-propagation}

Let $\vect{x}$ and $\vect{v}$ denote the position and velocity
of a target $T$, and let $R_r$ be a stationary monostatic radar
at $\vect{p}_r$. For a direct return, the one-way distance and the
unit vector from the radar to the target are
\begin{equation}
\label{eq:direct-geometry}
d_r=\|\vect{x}-\vect{p}_r\|,\qquad
\vect{u}_{rT}=\frac{\vect{x}-\vect{p}_r}{d_r}.
\end{equation}
With array-axis unit vector
$\hat{\vect{\mu}}_r=(\cos\phi_r,\sin\phi_r)^{\mathsf T}$,
the ideal range, signed range rate (Doppler), and spatial frequency are
\begin{equation}
\label{eq:direct-measurements}
\begin{aligned}
\rho_{rT}&=d_r,\qquad \nu_{rT}=\vect{u}_{rT}^{\mathsf T}\vect{v},\\
\omega_{rT}&=\pi\hat{\vect{\mu}}_r^{\mathsf T}\vect{u}_{rT}.
\end{aligned}
\end{equation}

\begin{figure}[!t]
\centering
\includegraphics[width=\columnwidth]{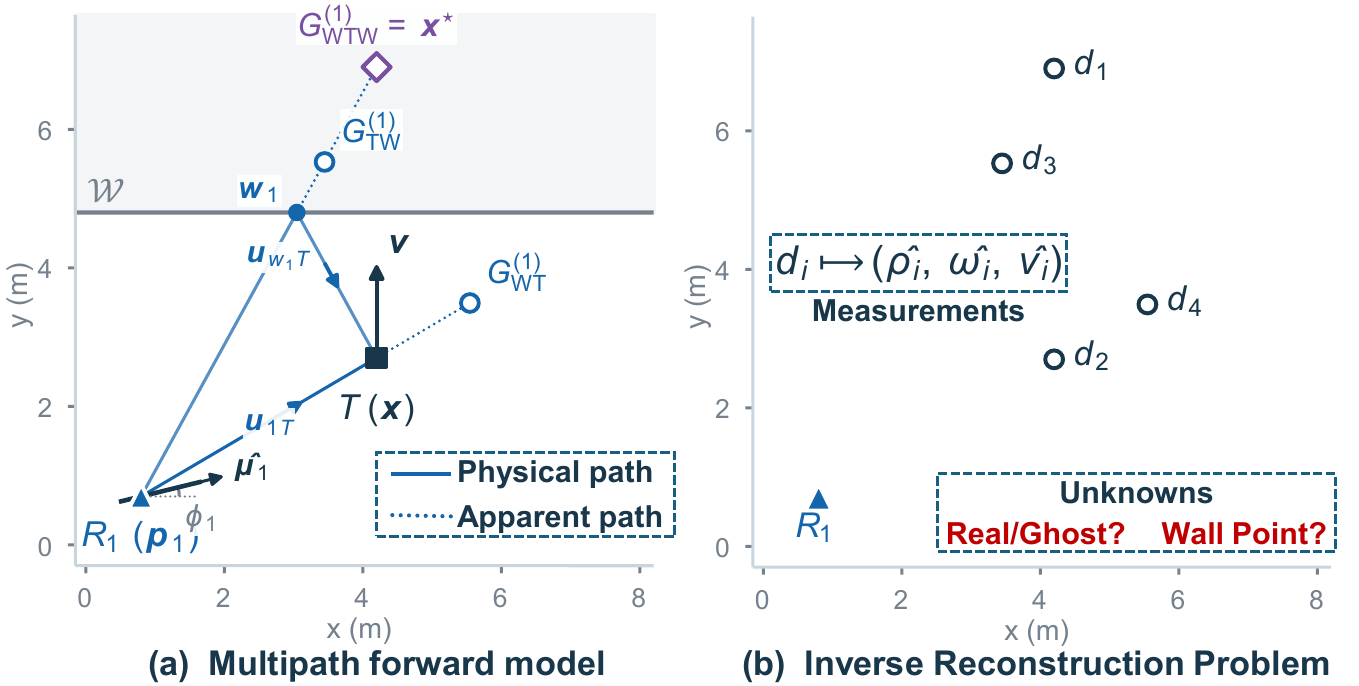}
\caption{Single-view geometry. (a) One person and one wall can produce a direct return and up to three ghosts. (b) The radar measures range, spatial frequency, and Doppler for each detection. The return type and wall reflection point are unknown.}
\label{fig:geometry-collaboration}
\end{figure}

Consider a stationary planar reflector, as in
Fig.~\ref{fig:geometry-collaboration}(a), with specular reflection
point $\vect{w}_r$. The one-way distance from the radar to the
target via the wall is
\begin{equation}
\label{eq:reflected-distance}
q_r=\|\vect{w}_r-\vect{p}_r\|+\|\vect{x}-\vect{w}_r\|.
\end{equation}
For a round-trip path of length $L$, the radar reports $\rho=L/2$
and $\nu=\dot L/2$, with positive Doppler for increasing path
length. The one-way path-length rates are
\begin{equation}
\label{eq:multipath-doppler}
\dot d_r=\vect{u}_{rT}^{\mathsf T}\vect{v},\qquad
\dot q_r=\vect{u}_{w_rT}^{\mathsf T}\vect{v},
\end{equation}
where $\vect{u}_{w_rT}=(\vect{x}-\vect{w}_r)/\|\vect{x}-\vect{w}_r\|$.
By the law of specular reflection, the motion of the reflection
point along the wall does not contribute to the path-length derivative.
We restrict attention to the paths in Table~\ref{tab:multipath-paths},
with at most two reflections off a single wall. The spatial frequency
is as in \Eq{eq:direct-measurements}, using the unit vector along
the indicated bearing. For first-order reflections, the departure and arrival directions generally differ, which can affect virtual-array angle estimation~\cite{feng2022}. We use the measured spatial frequency as a coarse constraint on the arrival direction, in conjunction with the finer range and Doppler measurements.

\begin{table}[!t]
\caption{Ideal radar measurements for each path. $W$ denotes a
reflection at $\vect{w}_r$. Path order counts wall reflections.}
\label{tab:multipath-paths}
\centering
\footnotesize
\setlength{\tabcolsep}{2pt}
\renewcommand{\arraystretch}{1.6}
\begin{tabular*}{\columnwidth}{@{\extracolsep{\fill}}llccc@{}}
\toprule
\shortstack[l]{Path\\(order)} & Propagation &
\shortstack{Range\\$\rho$ (m)} & \shortstack{Doppler\\$\nu$ (m/s)} &
\shortstack{Bearing\\toward} \\
\midrule
Direct (0) & $R_r\!\to\!T\!\to\!R_r$ &
$d_r$ & $\dot d_r$ & $T$ \\
\addlinespace[2pt]
WT (1) & $R_r\!\to\!W\!\to\!T\!\to\!R_r$ &
\multirow{2}{*}{$\tfrac{1}{2}(d_r+q_r)$} &
\multirow{2}{*}{$\tfrac{1}{2}(\dot d_r+\dot q_r)$} & $T$ \\
TW (1) & $R_r\!\to\!T\!\to\!W\!\to\!R_r$ &
 & & $\vect{w}_r$ \\
\addlinespace[2pt]
WTW (2) & $R_r\!\to\!W\!\to\!T\!\to\!W\!\to\!R_r$ &
$q_r$ & $\dot q_r$ & $\vect{w}_r$ \\
\bottomrule
\end{tabular*}
\end{table}

\subsection{Cross-View Position and Velocity Constraints}
\label{subsec:multipath_geometry-collaborative-evidence-and-its-limits}

We now examine how the additional constraints provided by a second radar view aid in distinguishing targets from ghosts and estimating target states.

\begin{figure}[!t]
\centering
\includegraphics[width=\columnwidth]{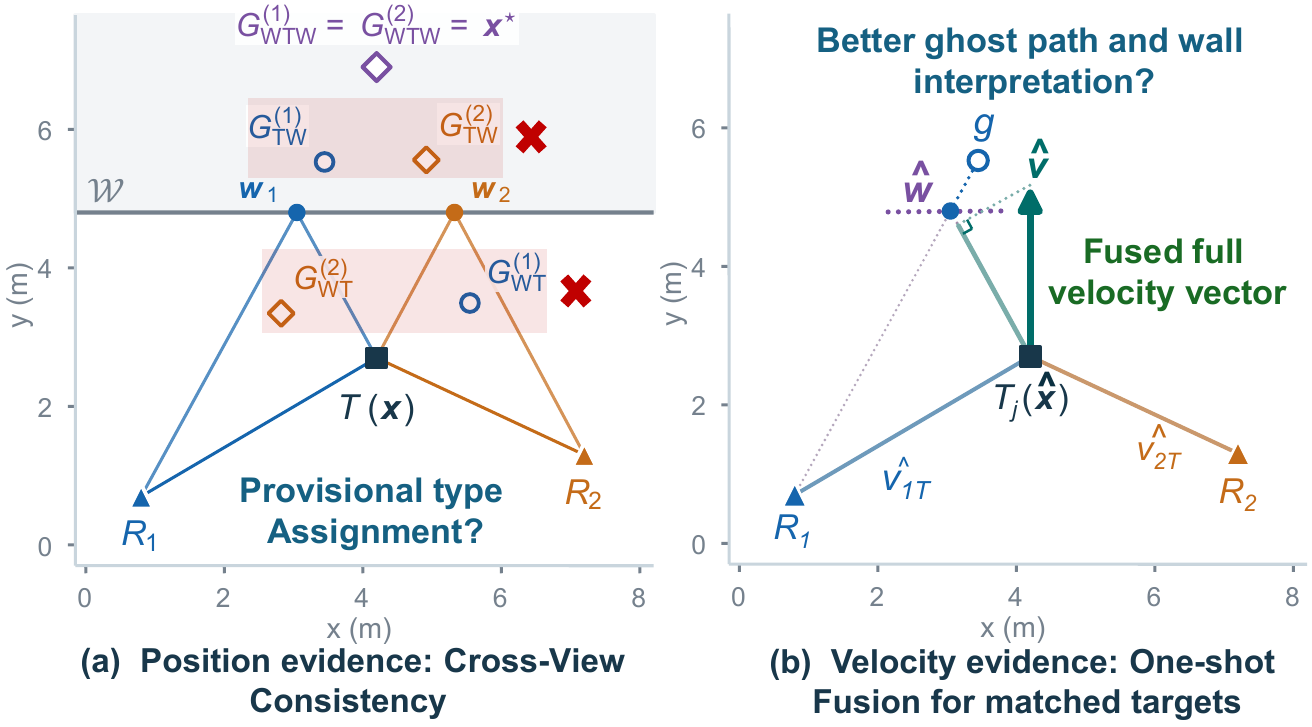}
\caption{Evidence from two radar views. (a) Spatial consistency of direct returns and of the same-wall mirror image. (b) Two independent Doppler projections provide the planar velocity, which can be used to interpret an individual reflected return.}
\label{fig:multiview-evidence}
\end{figure}

\noindent
\emph{Provisional target identification:}
Consider the apparent locations obtained by interpreting all detections
as direct returns. For calibrated radars, direct returns from the same target should agree in apparent
location, whereas the apparent locations of first-order ghosts generally
depend on the observing radar
(Fig.~\ref{fig:multiview-evidence}(a)). Spatial agreement therefore
provides evidence for direct propagation. However, WTW returns from the same wall can also agree across views: their range, spatial frequency and Doppler are those of direct returns from a virtual target with mirrored position and velocity. On the other hand, a real target in the common FoV may not be detected in both views (e.g., due to occlusion). We therefore use matched
detections only as \emph{provisional} target references.

\noindent
\emph{Velocity estimation:} Given two direct views of a target,
the range rates provide two projections of its velocity:
\begin{equation}
\label{eq:collaborative-velocity}
\begin{pmatrix}\nu_{1T}\\\nu_{2T}\end{pmatrix}
=U\vect{v},\qquad
U=\begin{pmatrix}\vect{u}_{1T}^{\mathsf T}\\\vect{u}_{2T}^{\mathsf T}\end{pmatrix}.
\end{equation}
Thus, we can estimate both components of velocity in a single frame when the two lines of sight are not collinear (Fig.~\ref{fig:multiview-evidence}(b)), albeit with increased sensitivity to Doppler measurement errors as the lines of sight approach collinearity. 

\subsection{Interpreting an Individual Multipath Return}
\label{subsec:multipath_geometry-inference-ambiguity-from-a-single-view}
\label{subsec:multipath_geometry-path-visibility-and-incomplete-observations}

Suppose that we know the target position, and that an ideal multipath measurement $(\rho,\omega,\nu)$ at radar $R_r$ has been correctly associated with the target and its path type.
What does knowledge of the full planar velocity provide beyond that of radial velocity alone?

From Table~\ref{tab:multipath-paths}, $q_r=2\rho-d_r$ for WT and TW,
and $q_r=\rho$ for WTW. Since $q_r>d_r$ for a reflected path, the range constrains $\vect{w}_r$ to the ellipse
\begin{equation}
\label{eq:wall-ellipse}
\|\vect{w}_r-\vect{p}_r\|+\|\vect{w}_r-\vect{x}\|=q_r.
\end{equation}
For TW and WTW, the spatial frequency specifies a ray from the radar towards the reflection point. This ray has a unique intersection with this ellipse (since the radar is a focus), which suffices to determine a candidate reflection point. In this case, the velocity simply provides an additional Doppler consistency test.  

\begin{figure}[!t]
\centering
\includegraphics[width=\columnwidth]{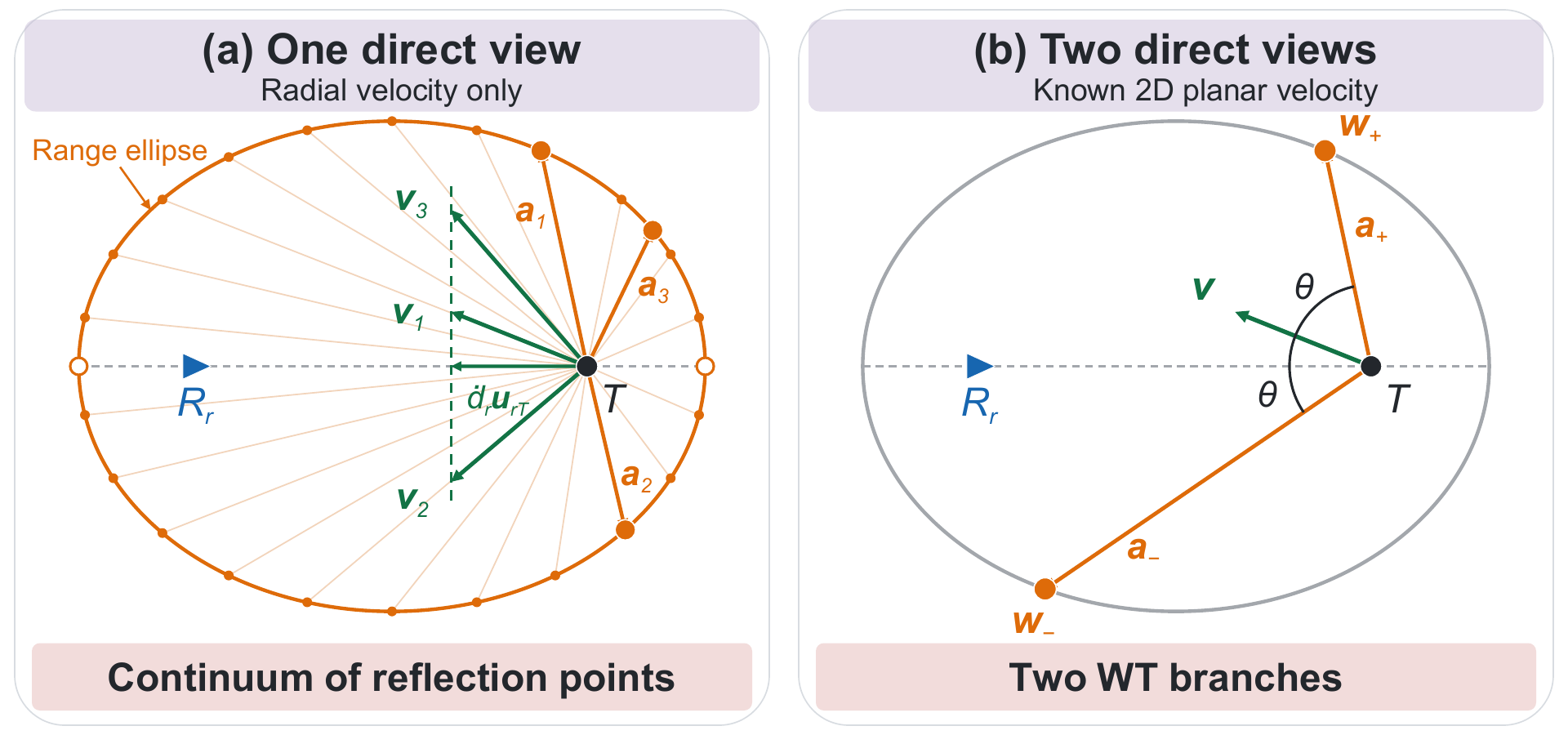}
\caption{WT ambiguity for fixed measurements at $R_r$.
(a) Without further velocity or visibility constraints, \Eq{eq:wt-direction}
determines the tangential component of $\vect{v}_i$ for any $\vect{a}_i$
not parallel to the line of sight (open circles: excluded here).
(b) Two non-collinear direct views determine $\vect{v}$, and
\Eq{eq:wt-direction} fixes $\theta$ for nonzero velocity but provides no
directional information otherwise.}
\label{fig:wt-ambiguity}
\end{figure}

For WT, however, the arrival direction is that of the target. Let $\vect{a}$ be a unit vector from the target towards the reflection point. The Doppler constraint is
\begin{equation}
\label{eq:wt-direction}
\vect{a}^{\mathsf T}\vect{v}=\dot d_r-2\nu.
\end{equation}
As illustrated in Fig.~\ref{fig:wt-ambiguity}, knowledge of the planar velocity constrains the angle between the velocity and the direction to the reflection point, reducing the continuum of candidates on the ellipse to at most two (the WT branches). By the law of specular reflection, the
candidate wall is tangent to the ellipse at the reflection point.

\begin{figure*}[!b]
\centering
\includegraphics[width=\textwidth]{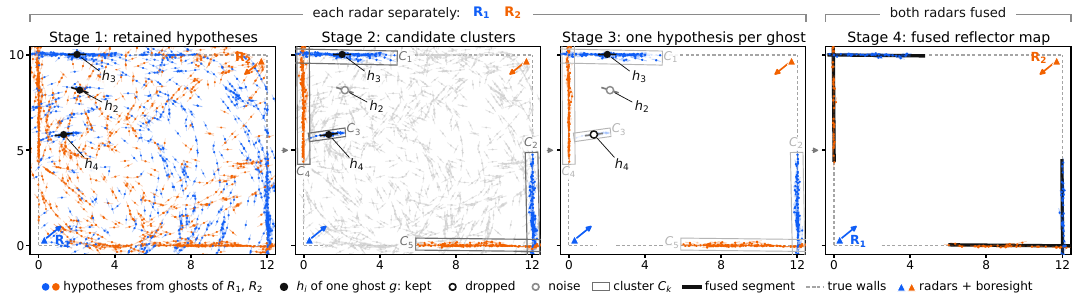}
\caption{Stages of Reconstruction, seen from the perspective of one ghost $g$, observed by $R_1$. Stage~1 retains three hypotheses for $g$. $h_2$ is labeled as noise in Stage~2 clustering. Stage~3 further removes $h_4$ as a part of cross-cluster disambiguation, so only $h_3$ remains. Stage~4 reclusters the surviving points from both radars, and fits straight line segments, giving rise  to maps.}
\label{fig:reconstruction-flow}
\end{figure*}
Thus, given the position and nonzero planar velocity of a candidate target, a single ghost measurement constrains the possible reflector geometries to at most four (two for WT and one each for TW and WTW). We use such geometric candidates to initialize a joint fit of the target state and reflection point in Section~\ref{subsubsec:collaborative-multi-hypothesis-generation}.

\subsection{Exploiting Reflector Stationarity}

In a given frame, hypotheses involving different targets and path types can fit a ghost almost equally well. Even for a given target--ghost pair, the two WT branches can yield distinct reflector geometries with identical ideal measurements. We therefore retain competing hypotheses, deferring the choice among them until evidence regarding reflector geometry has been accumulated across frames.

As targets move, the reflection points on a stationary reflector change, but under our piecewise-linear model they lie on a common line with a fixed orientation. We exploit this common geometry, together with measurement fit, to select among competing hypotheses. Since incorrect interpretations can also yield geometrically consistent reflection points, we seek further evidence for the existence of a reflector by testing whether its geometry can be inferred from observations in separate time windows.

\subsection{Inference Strategy}
\label{subsec:framework-framework-overview-and-information-flow}

The preceding geometric considerations lead to a multistage inference strategy. We first obtain provisional target references and candidate ghosts (Stage 0, Section~\ref{sec:provisional-target-and-ghost-identification}), followed by a four-stage procedure for reflector mapping (Section~\ref{sec:collaborative-reflector-mapping}; see Figure~\ref{fig:reconstruction-flow}).\\
{\it Stage 0: Provisional target and ghost identification.} We associate detections based on cross-view spatial consistency, fusing each matched pair to obtain a provisional estimate of target position and velocity. We retain unmatched detections in the common FoV as candidate ghosts.\\
{\it Stage 1: Collaborative multi-hypothesis generation.} We generate and retain competing hypotheses for the target, propagation path and reflector geometry associated with each candidate ghost. For each hypothesis, we jointly refine the estimates of the target state and reflection point using the ghost measurement and the two measurements associated with the provisional target.\\
{\it Stage 2: Identification of candidate reflectors.} For each radar, we cluster the reflection point estimates and associated reflector orientations accumulated across frames.\\
{\it Stage 3: Ghost-level ambiguity resolution.} We select among competing hypotheses for each ghost based on collective support for candidate reflectors and the measurement fit of individual hypotheses.\\
{\it Stage 4: Cross-view consolidation and reflector extraction.} We pool the surviving reflection point estimates across radars to exploit their complementary illumination of the reflectors. For recordings spanning multiple time windows, we exploit recurrence of reflector geometry across windows before extracting wall segments.

Collaboration occurs at the measurement level in Stages 0 and 1 and at the level of reflector geometry in Stage 4. We perform Stages 2 and 3 separately for each radar, since the error statistics of the estimated reflection points and the relative support for different reflectors depend on the observing radar. The recovered reflector map, in turn, aids ghost suppression in subsequent observations by providing evidence against direct-path interpretations that entail crossing mapped walls.

\section{Provisional Target and Ghost Identification}
\label{sec:provisional-target-and-ghost-identification}

We now describe Stage 0, introducing a measurement error model also used in Stage 1.

\noindent
\textit{Measurement error model:} A given error in spatial frequency translates into a larger Cartesian position error as the range increases or the bearing moves away from boresight. To account for the geometry of measurement uncertainty, we model errors in range, spatial frequency and Doppler as independent zero-mean Gaussian random variables with nominal standard deviations set by the radar resolutions:
\begin{equation}\label{eq:framework-noise-scales}
\sigma_a=\Delta_a/\sqrt{12},\quad
a\in\{\rho,\omega,\nu\},
\end{equation}
where $\Delta_a$ denotes the resolution in measurement $a$. The variance $\Delta_a^2/12$ corresponds to that of a uniform error over a resolution cell.
The objective of this model is to account for the geometry of
measurement uncertainty in weighting residuals, rather than to
accurately characterize the statistics of target centroid errors. 

\subsection{Cross-View Measurement Consistency}
\label{subsubsec:cross-view-measurement-consistency}

\begin{figure}[!t]
\centering
\includegraphics[width=\columnwidth]{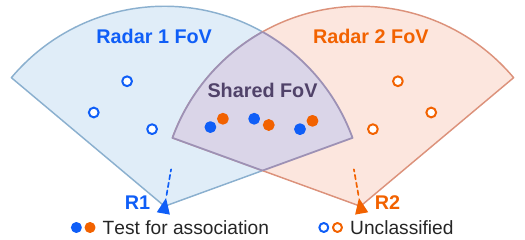}
\caption{Cross-view association uses detections whose apparent positions lie in the shared FoV (filled circles). Detections outside the overlap (open circles) remain unclassified.}
\label{fig:framework-fov-overlap}
\end{figure}

In each frame, we restrict cross-view association to detections whose apparent positions lie in the common FoV, as shown in Fig.~\ref{fig:framework-fov-overlap}. %
For a candidate position with non-collinear views, the two Doppler measurements can be fitted exactly by choosing the planar velocity in \Eq{eq:collaborative-velocity}. We therefore base association on measurements of range and spatial frequency. For detections $m$ at $R_1$ and $n$ at $R_2$, let $i_1=m$, $i_2=n$. Using the direct-path measurement model (\Eq{eq:direct-geometry}--\Eq{eq:direct-measurements}), we define the weighted squared residual
\begin{equation}\label{eq:framework-spatial-fit}
L_{mn}(\vect{x})=\sum_{r=1}^{2}\left[
\frac{(\hat\rho_{r i_r}-\rho_{rT}(\vect{x}))^2}{\sigma_\rho^2}
+\frac{(\hat\omega_{r i_r}-\omega_{rT}(\vect{x}))^2}{\sigma_\omega^2}
\right].
\end{equation}
The maximum likelihood (ML) position estimate and the corresponding fit residual are
\begin{equation}\label{eq:framework-spatial-residual}
\hat{\vect{x}}_{mn}=\argmin_{\vect{x}}L_{mn}(\vect{x}),\qquad
\xi_{mn}=L_{mn}(\hat{\vect{x}}_{mn}).
\end{equation}

\subsection{Cross-View Association and Target State Estimation}
\label{subsubsec:target-association-and-state-estimation}

Our cross-view matching procedure, termed maximum-likelihood-based association (MLA), uses the residual $\xi_{mn}$ in \Eq{eq:framework-spatial-residual}. For direct observations of the same target, we fit two position coordinates to four spatial measurements. This motivates the use
of a $\chi^2_2$ distribution (i.e., an exponential distribution with mean $2$), with CDF $F(\xi)=1-e^{-\xi/2}$, as a nominal model for the minimized residual $\xi$. We use its 95th percentile to set the consistency gate:
\begin{equation}\label{eq:framework-consistency-gate}
\xi_{mn}\le\eta_{\mathrm{gate}},\qquad
\eta_{\mathrm{gate}}=F^{-1} (0.95) = - 2 \log 0.05 \approx5.99.
\end{equation}

Since a detection from one radar can pass the gate with several detections from the other radar, we select one-to-one matches using the Hungarian algorithm~\cite{kuhn1955hungarian} with pairwise costs
\begin{equation}\label{eq:framework-assignment-cost}
C_{mn}=\begin{cases}
F( \xi_{mn}) = 1-\exp(-\xi_{mn}/2),&\xi_{mn}\le\eta_{\mathrm{gate}},\\
B,&\text{otherwise}.
\end{cases}
\end{equation}
For a pair that passes the gate, this cost is the nominal probability that two direct observations of the same target yield a smaller fit residual. The cost is approximately linear in $\xi_{mn}$ for small residuals, with exponentially decreasing sensitivity to the residual. This favors associations exhibiting strong spatial consistency without allowing relatively poor fits to dominate the assignment.  We choose $B$ larger than any total admissible cost, thereby maximizing the number of admissible matches before minimizing their total cost. Pairs assigned $B$ are subsequently discarded.

For each accepted pair $(m,n)$, we obtain a provisional target reference $T_j$ with planar state $\vect{z}=(\vect{x}^{\mathsf T},\vect{v}^{\mathsf T})^{\mathsf T}$ by including Doppler measurements in the ML fit~\cite{mmsnap}:
\begin{equation}\label{eq:framework-target-state-fit}
\begin{aligned}
\hat{\vect{z}}_j
&=\argmin_{\vect{z}}\sum_{r=1}^{2}\Bigg[
  \frac{(\hat\rho_{r i_r}-\rho_{rT})^2}{\sigma_\rho^2}
  +\frac{(\hat\omega_{r i_r}-\omega_{rT})^2}{\sigma_\omega^2}\\
&\hspace{5em}{}+\frac{(\hat\nu_{r i_r}-\nu_{rT})^2}{\sigma_\nu^2}
\Bigg],
\end{aligned}
\end{equation}
where $(\rho_{rT},\omega_{rT},\nu_{rT})$ are the direct-path predictions in \Eq{eq:direct-measurements} at $\vect{z}$. 
We retain the original measurement triples from both radars for joint refinement of the target state and reflector geometry in Stage~1.

\subsection{Unmatched Detections as Candidate Ghosts}
\label{subsubsec:multipath-candidate-retention}

Unmatched detections in the common FoV can be ghosts, false alarms or direct returns missed by the other radar. We retain these as candidate ghosts for reflector mapping.

\section{Collaborative Reflector Mapping}
\label{sec:collaborative-reflector-mapping}

We now describe the four stages of reflector mapping depicted in Fig.~\ref{fig:reconstruction-flow}.

\subsection{Stage 1: Collaborative Multi-Hypothesis Generation}
\label{subsubsec:collaborative-multi-hypothesis-generation}

\begin{figure*}[!t]
\centering
\includegraphics[width=\textwidth]{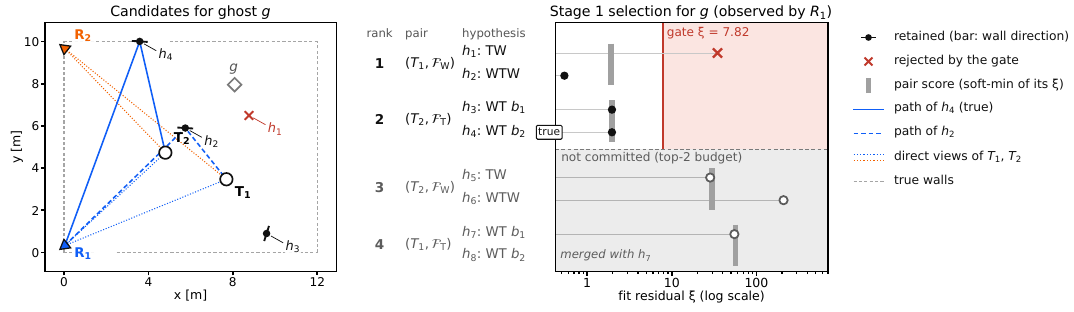}
\caption{Stage~1 hypotheses for one ghost $g$ observed by $R_1$ in a two-person simulation. The left panel shows the candidate reflection points. The right panel shows the fit residuals $\xi$, grouped into target--family pairs ranked by pair score. The WTW fit to $T_1$ ($h_2$) has the smallest residual, but the correct WT fit to $T_2$ ($h_4$) belongs to the second-ranked pair. The gate excludes $h_1$, while retaining both top-ranked pairs preserves $h_4$ for Stages~2--3.}
\label{fig:stage1-selection}
\end{figure*}

For a candidate ghost $g$ observed by radar $R_s$, we consider each provisional target $T_j$ in the same frame and the three path types $\tau\in\{\mathrm{WT},\mathrm{TW},\mathrm{WTW}\}$. Since WT can have two branches, we generate up to four hypotheses per target (Fig.~\ref{fig:stage1-selection}).

\noindent
\textit{Joint estimation of target state and reflection point:}
Errors in the provisional target state can translate into large errors in inferred reflector geometry. We therefore jointly fit the target state $\vect{z}$ and reflection point $\vect{w}$ to three measurement triples (range, spatial frequency and Doppler): $\vect{y}_{T_j,r}$ from each radar $R_r$ for target $T_j$, and $\vect{y}_g=(\hat\rho_g,\hat\omega_g,\hat\nu_g)^{\mathsf T}$
from the observing radar $R_s$ for ghost $g$. For a hypothesis $h$ assigning $g$ to $T_j$ and path $\tau$, the ML fit under the measurement error model of \Secref{sec:provisional-target-and-ghost-identification} minimizes
\begin{equation}\label{eq:stage1-joint-fit}
J_h(\vect{z},\vect{w}) = \sum_{r=1}^{2}
\lVert\vect{y}_{T_j,r}-\vect{f}_r(\vect{z})\rVert_{\bSigma^{-1}}^2
+ \lVert\vect{y}_g-\vect{f}_{s,\tau}(\vect{z},\vect{w})\rVert_{\bSigma^{-1}}^2.
\end{equation}
Here $\vect{f}_r$ denotes the direct-path measurement function at $R_r$, and $\vect{f}_{s,\tau}$ the reflected-path function at $R_s$ (\Secref{sec:multipath-geometry}). We use the notation $\|\vect{e}\|_{\bSigma^{-1}}^2=\vect{e}^{\mathsf T}\bSigma^{-1}\vect{e}$, where $\bSigma=\operatorname{diag}(\sigma_\rho^2,\sigma_\omega^2,\sigma_\nu^2)$. We allow the fitted target state to vary across hypotheses, including those for different ghosts in the same frame.

\noindent
\textit{Initialization using multipath geometry:} 
We initialize the target state with the provisional estimate
$\hat{\vect{z}}_j=(\vect{x}^0,\vect{v}^0)$ and use the geometric
constructions in Section~\ref{subsec:multipath_geometry-inference-ambiguity-from-a-single-view}
to obtain initial estimates of the reflection point. To obtain
a valid range ellipse, we consider only target--ghost pairs
for which $\hat\rho_g>d_s^0=\|\vect{x}^0-\vect{p}_s\|$.

For TW and WTW, the initial reflection point is the
intersection of the ray specified by the measured spatial
frequency with the range ellipse in
\Eq{eq:wall-ellipse}, with $q_s=2\hat\rho_g-d_s^0$ for TW
and $q_s=\hat\rho_g$ for WTW.

For WT, we use the Doppler measurement to determine candidate
directions from the target to the reflection point.
From \Eq{eq:wt-direction}, the angle $\theta$ between this
direction and $\vect{v}^0$ satisfies
$\cos\theta=(\nu_{sT}^0-2\hat\nu_g)/\|\vect{v}^0\|$,
where $\nu_{sT}^0$ is the predicted direct-path Doppler.
When this constraint yields two directions, with unit
vectors $\vect{a}_\pm$, their intersections with the range
ellipse give the initial reflection points
\begin{equation}\label{eq:stage1-wt-seeds}
\vect{w}_\pm^0=\vect{x}^0+
\frac{q^2-(d_s^0)^2}
{2[q+(\vect{x}^0-\vect{p}_s)^{\mathsf T}\vect{a}_\pm]}
\vect{a}_\pm,\quad q=2\hat\rho_g-d_s^0.
\end{equation}

For each initial reflection point, we use the
Levenberg--Marquardt algorithm to jointly refine the target
state and reflection point. We denote the resulting estimates
by $(\hat{\vect{z}}_h,\hat{\vect{w}}_h)$ and the fit residual
by $\xi_h=J_h(\hat{\vect{z}}_h,\hat{\vect{w}}_h)$.
For WT, the two initializations allow us to explore distinct
local minima corresponding to the two geometric branches.

\noindent
\textit{Hypothesis budgeting and gating:}  Unlike cross-view association in Stage~0, we do not impose one-to-one associations: a target can give rise to multiple ghosts, and several provisional targets may provide plausible explanations for a given ghost. We therefore rank and retain hypotheses separately for each ghost. To preserve competing reflector geometries while limiting the number of hypotheses passed to subsequent stages, we organize hypotheses into target--family pairs.
For a given target, we group the two WT branches into a family $\mathcal F_{\mathrm T}$ (arrival from the target) and the TW and WTW fits into a family $\mathcal F_{\mathrm W}$ (arrival from the wall). We rank these pairs by the negative log of the average of the two relative fit likelihoods, scaled by two:
\begin{equation}\label{eq:stage1-family-score}
S(\xi_1,\xi_2)=-2\log\!\left[\frac{e^{-\xi_1/2}+e^{-\xi_2/2}}{2}\right].
\end{equation}
If a valid fit is not obtained for a hypothesis, we set the corresponding likelihood term inside the logarithm to zero. For each ghost, we choose to retain at most four hypotheses by selecting the two lowest-scoring target--family pairs across all provisional targets.

Since a target--family pair can rank highly on the strength of a good fit for just one of its members, we now gate the retained hypotheses individually.
Fitting six parameters (four for the target state and two for the reflection point) to nine measurements motivates a nominal $\chi^2_3$ model for the residual. We use its 95th percentile to set the gate:
\begin{equation}\label{eq:stage1-gate}
\xi_h\le F^{-1}_{\chi^2_3}(0.95)\approx7.815.
\end{equation}
Figure~\ref{fig:stage1-selection} illustrates the role of retaining alternatives: the correct WT hypothesis belongs to the second-ranked target--family pair.

\noindent
\textit{Local bias correction and output:} Even with zero-mean measurement errors, the nonlinear
dependence of the estimated reflection points on the measurements can result in systematic displacements that persist as we accumulate reflection points. We seek to correct for the bias due to ghost measurement errors, holding the fitted target state fixed.

From a second-order Taylor expansion, the leading bias in component $i$ of the reflection point estimate is $\tfrac12\operatorname{tr}(H_i\bSigma)$, where $H_i$ is the Hessian of the nonlinear map from ghost measurements to that component. Rather than explicitly compute Hessians, we estimate the bias using the Unscented Transform (UT)~\cite{julier2004} as follows.

For each retained hypothesis $h$, we use the predicted ghost measurement
$\bar{\vect{y}}_h=\vect{f}_{s,\tau}(\hat{\vect{z}}_h, \hat{\vect{w}}_h)$ as the nominal noise-free measurement and generate six perturbed measurements (sigma points):
\begin{equation}\label{eq:stage1-sigma-points}
\vect{y}_{h,a}^{\pm}
=\bar{\vect{y}}_h\pm\sqrt{3}\,\sigma_a\vect{e}_a,
\qquad a\in\{\rho,\omega,\nu\},
\end{equation}
where $\vect{e}_a$ is the unit vector along the measurement coordinate $a$. With equal weights, the sigma points have mean $\bar{\vect{y}}_h$ and covariance $\bSigma$.

For each perturbed measurement, we re-estimate the reflection point, initializing at $\hat{\vect{w}}_h$ and holding the target state at $\hat{\vect{z}}_h$. We estimate the bias
as the difference between the mean of the resulting reflection points $\vect{w}_{h,a}^{\pm}$ and the nominal reflection point $\hat{\vect{w}}_h$, and subtract it:
\begin{equation}\label{eq:stage1-bias-correction}
\begin{aligned}
\hat{\vect{b}}_h
&=\frac{1}{6}\sum_{a\in\{\rho,\omega,\nu\}}
(\vect{w}_{h,a}^{+}+\vect{w}_{h,a}^{-})
-\hat{\vect{w}}_h,\\
\vect{w}^{\mathrm{corr}}_h
&=\hat{\vect{w}}_h-\hat{\vect{b}}_h.
\end{aligned}
\end{equation}
We now use the law of specular reflection to estimate the reflector orientation at the corrected reflection point: the wall normal bisects the angle between the rays from this point to the observing radar and the fitted target position. Denoting the wall-tangent orientation by
$\theta_h\in[0,\pi)$, we pass to Stage~2 the corrected reflection points within the observing radar's FoV, together with their orientations, fit residuals and target--path associations.

\subsection{Stage 2: Candidate Reflector Identification}
\label{subsubsec:candidate-reflector-structure-through-oriented-clustering}

Hypotheses corresponding to the same stationary reflector
should yield reflection point estimates lying near a common
line, with similar reflector orientations. We exploit this
geometric structure to identify candidate reflectors.

For each observing radar $R_s$, we apply
DBSCAN~\cite{ester1996dbscan} to the set $\mathcal H_s$ of
hypotheses accumulated over a time window, using the corrected
reflection points $\vect{w}_h^{\mathrm{corr}}$ and tangent
orientations $\theta_h$ to define neighborhoods.
In addition to requiring proximity of reflection points
and similarity of their orientations, we test whether the
line specified by each hypothesis passes close to the
reflection point of the other. This helps distinguish nearby
parallel reflectors.

Let $\Delta\vect{w}_{hh'}=\vect{w}_{h'}^{\mathrm{corr}}
-\vect{w}_{h}^{\mathrm{corr}}$ and let
$\vect{n}_h=(-\sin\theta_h,\cos\theta_h)^{\mathsf T}$
be the unit wall normal. We define the angular difference
and the maximum of the two point-to-line distances as
\begin{equation}\label{eq:stage2-geometric-disagreement}
\begin{aligned}
\Delta\theta_{hh'}
&=\min\!\left(|\theta_h-\theta_{h'}|,
\,\pi-|\theta_h-\theta_{h'}|\right),\\
d_{\perp,hh'}
&=\max\!\left(
\left|\vect{n}_h^{\mathsf T}\Delta\vect{w}_{hh'}\right|,
\left|\vect{n}_{h'}^{\mathsf T}\Delta\vect{w}_{hh'}\right|
\right).
\end{aligned}
\end{equation}
Two hypotheses are neighbors if they satisfy all three
geometric criteria:
\begin{equation}\label{eq:stage2-neighborhood}
h'\in\mathcal N(h)\quad\Longleftrightarrow\quad
\begin{cases}
\|\Delta\vect{w}_{hh'}\|_2\le\varepsilon_{\mathrm{pos}},\\
\Delta\theta_{hh'}\le\varepsilon_\theta,\\
d_{\perp,hh'}\le\varepsilon_\perp.
\end{cases}
\end{equation}
A hypothesis $h$ constitutes a core point if
$|\mathcal N(h)|\ge N_{\min}$, counting $h$ itself.
We discard unclustered hypotheses and treat the resulting
density-connected clusters $C_k^{(s)}$ as candidate reflectors.

Several hypotheses for a given ghost can contribute to the
same candidate reflector or to different candidate reflectors.
We retain these competing interpretations, together with
their fit residuals, for disambiguation in Stage~3.

\begin{figure*}[!t]
\centering
\includegraphics[width=\textwidth]{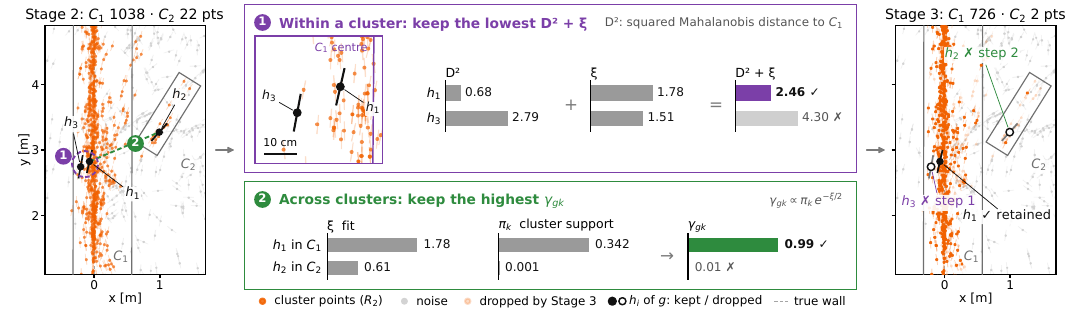}
\caption{Stage~3 selection for a ghost $g$ observed by $R_2$. Within $C_1$, $h_1$ lies closer to the cluster mean than $h_3$ ($D^2=0.68$ versus $2.79$) and thus minimizes $D^2+\xi$ despite its larger fit residual ($1.78$ versus $1.51$). Across clusters, $h_2$ in $C_2$ has the smallest residual ($\xi=0.61$), but stronger support for $C_1$ ($\pi_1=0.342$, $\pi_2=0.001$) gives $h_1$ the higher responsibility. Only 2 of the 22 points in the false cluster $C_2$ survive Stage~3.}
\label{fig:stage3-disambiguation}
\end{figure*}

\subsection{Stage 3: Ghost-Level Ambiguity Resolution}
\label{subsubsec:ghost-level-ambiguity-resolution}

For each ghost, we seek an interpretation consistent with
both its measurements and the inferred reflector geometry.
We first select a representative hypothesis for each ghost
within each candidate reflector, and then use the collective
support for different reflectors to choose among these
representatives. We perform both steps separately for each
radar and time window.

\noindent
\textit{Within-cluster disambiguation:} For ghost $g$ in cluster $C_k=C_k^{(s)}$, let
$\mathcal I_{gk}$ denote its set of hypotheses. In addition to the fit residual $\xi_h$, we use the squared Mahalanobis distance $D_{hk}^2$ of the corrected reflection point from the cluster mean as a measure of geometric consistency. For an elongated cluster corresponding to a reflector, the Mahalanobis distance penalizes displacements transverse to the reflector more heavily than displacements along it. Combining these two measures of consistency, we select the representative
\begin{equation}\label{eq:stage3-mahalanobis}
h_{gk}^{\star}
=\argmin_{h\in\mathcal I_{gk}}\left(D_{hk}^2+\xi_h\right).
\end{equation}
If the minimizer is not unique, we discard this ghost--cluster pair rather than make an arbitrary choice of reflection point.

\noindent
\textit{Cross-cluster disambiguation:} Since a ghost can contribute to multiple candidate reflectors, the number of reflection points in a cluster is not necessarily a good measure of the support for that reflector. We therefore seek to estimate the relative support for different reflectors by accounting for competing interpretations of all ghosts observed over the time window, using global-consensus-based expectation--maximization (GC-EM).

We model candidate reflectors as mixture components, with latent cluster assignment $Z_g$ for ghost $g$ and mixture weights $P(Z_g=k\mid\boldsymbol{\pi})=\pi_k$. Let $\mathcal K_g$ denote the set of clusters with a surviving representative for ghost $g$. Having used geometric consistency to select the representative within each cluster, we use its measurement fit to quantify the evidence that ghost $g$ provides for that cluster. Letting $\xi_{gk}$ denote the fit residual of representative $h^\star_{gk}$, we use the relative likelihood under our Gaussian measurement model as the evidence score:
\begin{equation}\label{eq:stage3-fixed-evidence}
a_{gk}=
\begin{cases}
\exp(-\xi_{gk}/2), & k\in\mathcal K_g,\\
0, & k\notin\mathcal K_g.
\end{cases}
\end{equation}
We estimate the mixture weights by maximizing
\begin{equation}\label{eq:stage3-objective}
\begin{gathered}
\mathcal L(\boldsymbol{\pi})
=\sum_{g\in\mathcal G}\log\!\left(
  \sum_{k\in\mathcal K_g}\pi_k a_{gk}
\right),\\
\pi_k\ge 0,\qquad \sum_k\pi_k=1,
\end{gathered}
\end{equation}
where $\mathcal G$ contains all ghosts with surviving hypotheses.

In the E-step, we distribute the support provided by each ghost among its candidate reflectors, with responsibilities determined by both the measurement fit and the mixture
weights:
\begin{equation}\label{eq:stage3-estep}
\gamma_{gk}^{(q)}
=\frac{\pi_k^{(q)}a_{gk}}
{\sum_{j\in\mathcal K_g}\pi_j^{(q)}a_{gj}}.
\end{equation}
In the M-step, we update the mixture weights by aggregating this support across ghosts:
\begin{equation}\label{eq:stage3-mstep}
\pi_k^{(q+1)}
=\frac{1}{|\mathcal G|}\sum_{g\in\mathcal G}
\gamma_{gk}^{(q)}.
\end{equation}
For fixed evidence scores, the objective \Eq{eq:stage3-objective} is a sum of logarithms of linear
functions of the weights, hence concave on the simplex. Every local maximizer is therefore global.

Using the final weights, we select the representative with the highest responsibility for each ghost.  If multiple representatives attain the highest responsibility, we discard all hypotheses for that ghost rather than arbitrarily associate it with one of the candidate reflectors.
As illustrated in Fig.~\ref{fig:stage3-disambiguation}, collective support for a reflector can outweigh a smaller fit residual for a competing interpretation.

\begin{table}[!b]
\centering\footnotesize
\caption{Measurement and Framework Settings}
\label{tab:framework-parameters}
\setlength{\tabcolsep}{3pt}\renewcommand{\arraystretch}{1.6}
\begin{tabularx}{\columnwidth}{@{}>{\raggedright\arraybackslash}p{0.30\columnwidth}>{\raggedright\arraybackslash}X@{}}
\toprule Parameter group & Settings \\ \midrule
Measurement resolutions & Range $0.035\,\mathrm{m}$; Doppler $0.1534\,\mathrm{m/s}$; spatial frequency $\pi/4\,\mathrm{rad}$ \\
\addlinespace[5pt]
Per-radar FoV & Azimuth $\pm60^\circ$; range $18\,\mathrm{m}$ (simulation), $18.07\,\mathrm{m}$ (experiments) \\
\addlinespace[5pt]
Oriented clustering and reclustering & $N_{\min}=20$; $\varepsilon_{\mathrm{pos}}=1\,\mathrm{m}$; $\varepsilon_\theta=10^\circ$; $\varepsilon_\perp=0.10\,\mathrm{m}$ \\
\addlinespace[5pt]
Nominal window duration & 45\,s in Experiments~1--2, 50\,s in simulation and Experiment~3 \\
\bottomrule
\end{tabularx}
\end{table}

\subsection{Stage 4: Cross-View Consolidation\texorpdfstring{\\}{ }and Reflector Extraction}
\label{subsubsec:cross-view-consolidation-and-reflector-extraction}

Different radars provide complementary information about the geometry and extent of the same reflector. For each non-overlapping time window, we therefore pool the reflection points and associated orientations from Stage~3 across radar views in a common coordinate frame and recluster
them using \Eq{eq:stage2-neighborhood}.

\noindent
\textit{Temporal confirmation of reflectors:} Pooling data over a long interval can reinforce spurious reflectors as well as true ones. We seek further evidence for the existence of a reflector by testing for recurrence of its geometry across time windows. For recordings spanning multiple windows, we recluster the reflection points from the window-level clusters and confirm candidate reflectors supported by at least two distinct windows. Partial observations in different windows can thus support the same reflector.

\noindent
\textit{Extracting wall segments:} We now extract wall segments from the surviving clusters. To favor reflectors with substantial support, we rank surviving clusters by their number of reflection points, retaining clusters in decreasing order of size until they collectively account for at least 95\% of all surviving reflection points. For each retained cluster, we fit a line using unweighted principal component analysis (PCA). The extreme projections of the reflection points onto the fitted line delimit the observed wall segment.

Longer windows allow more reflection points to be accumulated for reflector identification, but, for a given recording duration, leave fewer opportunities for temporal confirmation. The window durations and other algorithm parameters used in our performance evaluation are listed in \Tabref{tab:framework-parameters}.
\section{Simulation-Based Evaluation}
\label{sec:simulation}
In simulation, we know the target, propagation path and wall that generate each ghost. We use this information to examine the contributions of spatial diversity and our approach to handling uncertainty, and to evaluate end-to-end performance.

\begin{figure}[!t]
\centering
\includegraphics[width=\columnwidth]{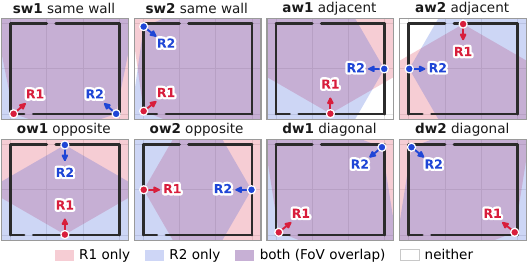}
\caption{Simulated radar layouts. Arrows show boresights.
Shading identifies each field of view and their overlap.}
\label{fig:sim-layouts}
\end{figure}

\subsection{Setup and Performance Metrics}
We simulate one to three people in a $12\times10\,\mathrm{m}$ room with two door openings, with five motion realizations for each target count and each of the eight radar layouts in Fig.~\ref{fig:sim-layouts} (120 runs, each with 6,000 frames at 50\,ms intervals). Direct returns are generated whenever unoccluded. For each radar, target and wall, we model the intermittent visibility of WT, TW and WTW paths by independent two-state Markov chains. When geometrically feasible, WT and TW returns are each observed in about 25\% of frames and WTW returns in about 15\%. Thus, either first-order return may be observed without the other. We add independent zero-mean Gaussian noise with standard deviations given by~\Eq{eq:framework-noise-scales} to the ideal range, spatial frequency and Doppler measurements before quantization. All methods receive the same unlabeled detections, including a mean of two false alarms per radar per frame. Table~\ref{tab:framework-parameters} gives the shared settings.

\textit{Target inference:} We assess detections whose apparent direct-path positions lie in the common FoV, provided the other radar reports a detection in that frame. The remaining detections are unclassified. The ghost suppression rate (GSR) is the fraction of eligible ghosts excluded from the target output. A correct pair comprises two direct returns from the same person in a frame. Pair precision (P) is the fraction of accepted pairs that are correct, recall (R) is the fraction of person--frames with direct returns at both radars for which the correct pair is recovered, and F1 is their harmonic mean. True candidate ghosts are true ghosts retained in the Stage~0 candidate table.

\textit{Reflector mapping:} The reconstructed map may closely fit the true walls while covering very little. To measure error, we sample all reconstructed segments every 5\,cm and average their distances to the nearest true wall. For coverage, we match segments to walls using a mean distance of at most 0.35\,m and an orientation difference of at most $15^\circ$. Segments that match no reference wall are termed spurious. Coverage is the union length of the projected intervals on the true walls, expressed as a fraction of true wall length (or in metres when indicated). Both measures use the common FoV unless otherwise stated. Within each layout, we pool association and hypothesis counts over realizations to compute the corresponding metrics and average map measures over runs. We report means and standard deviations (SDs) across layouts.

\begin{table}[!b]
\centering
\caption{Map-free cross-radar association.}
\label{tab:s5-gates}
\footnotesize\renewcommand{\arraystretch}{1.3}\setlength{\tabcolsep}{1.8pt}
\begin{tabular*}{\columnwidth}{@{\extracolsep{\fill}}llrrrr@{}}\hline
Targets & Gate & P & R & F1 & GSR \\\hline
1 & E0.5 & \textbf{83.2}$\pm$5.7 & 37.0$\pm$4.9 & 51.2$\pm$5.7 & \textbf{94.5}$\pm$1.6 \\
 & E1.0 & 78.2$\pm$5.3 & 69.2$\pm$4.9 & 73.4$\pm$4.9 & 86.0$\pm$3.5 \\
 & E95 & 70.9$\pm$5.6 & 82.3$\pm$2.2 & 76.1$\pm$4.0 & 77.0$\pm$4.5 \\
 & MLA & 74.6$\pm$7.0 & \textbf{83.4}$\pm$0.8 & \textbf{78.6}$\pm$4.0 & 76.2$\pm$4.9 \\
\hline
2 & E0.5 & \textbf{81.9}$\pm$6.4 & 37.0$\pm$5.0 & 50.9$\pm$6.0 & \textbf{94.1}$\pm$1.3 \\
 & E1.0 & 77.2$\pm$6.4 & 68.9$\pm$5.3 & 72.8$\pm$5.6 & 85.0$\pm$2.9 \\
 & E95 & 70.2$\pm$7.0 & 81.6$\pm$2.6 & 75.4$\pm$4.9 & 75.1$\pm$3.5 \\
 & MLA & 73.2$\pm$8.3 & \textbf{82.8}$\pm$1.2 & \textbf{77.5}$\pm$4.9 & 73.8$\pm$4.2 \\
\hline
3 & E0.5 & \textbf{80.7}$\pm$6.9 & 37.1$\pm$5.1 & 50.8$\pm$6.1 & \textbf{93.9}$\pm$1.3 \\
 & E1.0 & 75.6$\pm$7.0 & 68.6$\pm$5.2 & 71.9$\pm$5.8 & 84.3$\pm$2.8 \\
 & E95 & 68.4$\pm$7.8 & 81.2$\pm$2.7 & 74.1$\pm$5.4 & 73.6$\pm$3.2 \\
 & MLA & 71.4$\pm$9.1 & \textbf{82.4}$\pm$1.3 & \textbf{76.3}$\pm$5.5 & 72.2$\pm$4.1 \\
\hline\end{tabular*}
\par\smallskip\begin{minipage}{\columnwidth}Values are percentages (mean $\pm$ SD across eight layouts). P and R denote pair precision and recall. GSR uses eligible ghosts in the common FoV. Euclidean radii are 0.5, 1.0 and 1.657\,m. E95 uses the 95th percentile of true-pair distances over all evaluation runs. E95 and MLA use nominal 95\% gates before one-to-one assignment. Bold marks the highest mean per target count.\end{minipage}
\end{table}

\subsection{Exploiting Spatial Diversity}
\begin{figure}[!t]
\centering
\includegraphics[width=\columnwidth]{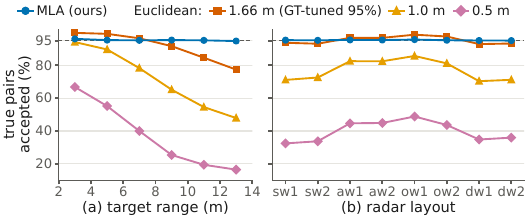}
\caption{True-pair acceptance before assignment by (a) mean 
measured range and (b) radar layout over 120 runs. The dashed 
line marks 95\% acceptance. The Euclidean gate tuned to 95\% 
overall (1.66\,m) spans 92.9--98.6\% across layouts.}
\label{fig:sim-generality}
\end{figure}

\textit{Cross-view association:} A given bearing error produces a larger displacement in apparent position at longer range. Even when tuned to accept 95\% of true pairs overall, a fixed Euclidean gate accepts 99.7\% at 2--4\,m but only 77.4\% at 12--14\,m before assignment. With maximum-likelihood-based association (MLA), the corresponding rates are 96.1\% and 94.8\%, with a single threshold maintaining acceptance near 95\% across placements (Fig.~\ref{fig:sim-generality}).

A tight gate rejects ghosts at the expense of direct-return pairs needed for mapping. With three people, the 0.5\,m Euclidean gate excludes 93.9\% of eligible ghosts but recovers only 37.1\% of true pairs. MLA recovers 82.4\% of true pairs while excluding 72.2\% of eligible ghosts, attaining the highest mean pair F1 among the tested gates at each target count (Table~\ref{tab:s5-gates}).

\begin{figure}[!t]
\centering
\includegraphics[width=\columnwidth]{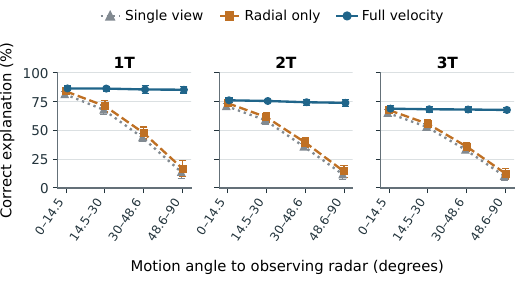}
\caption{True candidate ghosts retaining a correct Stage~1 
explanation, grouped by the angle between motion and the 
observing radar's line of sight. Motion toward or away from 
the radar falls in the first bin. All three fits inherit the 
same provisional assignments.}
\label{fig:s5-motion}
\end{figure}

\paragraph{Interpreting multipath}
Given identical provisional pairs, we compare three Stage~1 fits. The single-view fit uses only the observing radar's target measurements, while the radial-only fit additionally uses the second radar's range and spatial frequency measurements. The full-velocity fit incorporates its Doppler measurement as well. Both the single-view and radial-only fits assume motion along the observing radar's line of sight, $\mathbf{v}=\dot d_r\mathbf{u}_{rT}$. For nonzero radial velocity, \Eq{eq:wt-direction} then yields at most two candidate WT reflection points, symmetric about the radar--target line. As anticipated in Section~\ref{sec:multipath-geometry}, both fits become less effective for transverse motion, for which a small direct Doppler need not imply a small velocity projection along the reflected path (Fig.~\ref{fig:s5-motion}).

\begin{table}[!t]
\centering
\caption{Contribution of the second view to reflector reconstruction.}
\label{tab:s5-reach}
\footnotesize
\setlength{\tabcolsep}{12pt}
\renewcommand{\arraystretch}{1.25}
\begin{tabular}{@{}lrrr@{}}\hline
 & 1 target & 2 targets & 3 targets\\\hline
\multicolumn{4}{@{}l}{\itshape Reconstruction-to-wall distance (m)}\\
Single-view fit & 0.127$\pm$0.068 & 0.156$\pm$0.079 & 0.187$\pm$0.093\\
Radial only & 0.117$\pm$0.056 & 0.145$\pm$0.060 & 0.155$\pm$0.067\\
Full velocity & \textbf{0.078$\pm$0.043} & \textbf{0.101$\pm$0.047} & \textbf{0.113$\pm$0.059}\\[2pt]
\multicolumn{4}{@{}l}{\itshape Covered wall extent (m)}\\
Single-view fit & 11.40$\pm$2.61 & 13.87$\pm$2.06 & 13.21$\pm$3.14\\
Radial only & 17.30$\pm$3.96 & 20.26$\pm$5.04 & 19.25$\pm$5.00\\
Full velocity & \textbf{23.66$\pm$6.87} & \textbf{25.03$\pm$7.99} & \textbf{24.93$\pm$8.02}\\
\hline\end{tabular}
\par\smallskip
\begin{minipage}{\columnwidth}
The three Stage~1 fits share the same provisional assignments.
Values are mean $\pm$ SD across the six common layouts where
all three fits produce maps.
\end{minipage}
\end{table}
With three people, over the six common layouts in Table~\ref{tab:s5-reach}, adding the second spatial view increases recovered wall length from 13.21 to 19.25\,m and reduces mean reconstruction-to-wall distance from 0.187 to 0.155\,m. Incorporating its Doppler further extends coverage to 24.93\,m while reducing the mean distance to 0.113\,m. Across all 120 runs, the single-view and radial-only fits yield empty maps 30 and 14 times, respectively, whereas the full-velocity fit yields a map in every run.

\subsection{Handling Uncertainty in Reflector Inference}
\begin{figure}[!t]
\centering\includegraphics[width=\columnwidth]{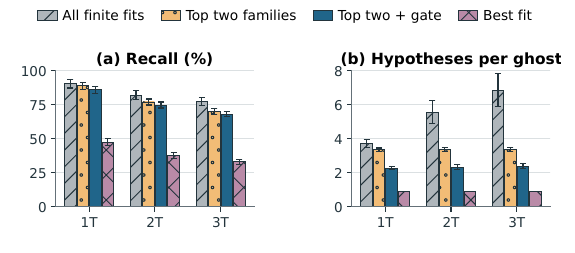}
\caption{Stage~1 hypothesis budgeting: fraction of true candidate ghosts retaining a correct explanation (a) and mean number of retained hypotheses per true candidate ghost, including those with no surviving fit (b).}
\label{fig:s5-budget}
\end{figure}

\textit{Hypothesis retention and ambiguity resolution:} Selecting the best fit in a frame can discard the correct interpretation before other returns can support it. Retaining the two best target--family pairs and gating their members preserves much of the recall of all finite fits with about 2.3 hypotheses per true candidate ghost (Fig.~\ref{fig:s5-budget}).

\begin{figure}[!t]
\centering\includegraphics[width=\columnwidth]{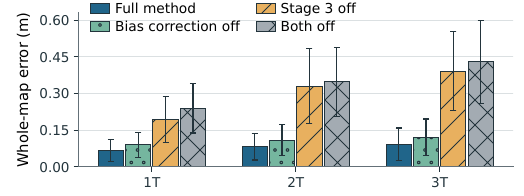}
\caption{Contribution of Stage~3 and local bias correction. Distance is computed over the entire reconstructed map for this ablation. With Stage~3 disabled, every clustered alternative passes to map construction. All four configurations return a map in every run.}
\label{fig:s5-ablation}\end{figure}

Clustering and ambiguity resolution use evidence from other returns to select among the retained hypotheses. With three people, a correct explanation survives Stage~3 for 52.0\% of true candidate ghosts, whereas selecting only the best fit at Stage~1 retains a correct explanation for 32.9\%. Of all detected true ghosts, just 37.0\% enter the candidate table and 19.6\% retain a correct explanation after Stage~3. With three people, disabling Stage~3 increases the mean reconstruction-to-wall distance over the entire map from about 0.09 to 0.39\,m. Omitting local bias correction has a smaller effect at each target count (Fig.~\ref{fig:s5-ablation}).

\textit{Recurrence across windows:} Incorrect hypotheses can also accumulate support over time. Across the 120 runs, pooled processing yields 79 spurious segments, compared with 14 and two using 100 and 50\,s windows, respectively. With three people, the mean reconstruction-to-wall distance decreases from 0.311 to 0.091\,m and coverage increases from 69.4\% to 89.8\% with 50\,s windows rather than pooling. Shorter windows can, however, reduce coverage when reflection evidence is scarce: with one person, reducing the window from 100 to 50\,s decreases coverage from 87.8\% to 81.7\%. We use 50\,s windows for the subsequent comparisons.

\textit{Learning geometry despite association errors:} Reciprocal WT and TW paths for a given target and wall share a reflection point, range and Doppler, and can be difficult to distinguish with coarse angular measurements. Associating a return with a nearby target can also yield a point near the same wall. With three people, only 80.1\% of final support hypotheses on true ghosts have correct target and path labels (including the WT branch where applicable), yet 96.0\% of their reflection points lie within 0.20\,m of the generating wall line (89.0\% even among incorrectly labeled hypotheses). Most label errors interchange WT and TW. Accurate reflector reconstruction thus need not require accurate interpretation of every multipath return.

\subsection{End-to-End Reflector Mapping}
\label{subsec:simulation-baselines}
\begin{table}[!t]
\centering
\caption{End-to-end mapping in the common FoV.}
\label{tab:s5-baselines}
\footnotesize\setlength{\tabcolsep}{13pt}
\renewcommand{\arraystretch}{1.25}
\begin{tabular}{@{}lrrr@{}}\hline
 & 1 target & 2 targets & 3 targets\\\hline
\multicolumn{4}{@{}l}{\itshape Reconstruction-to-wall distance, all segments (m)}\\
Chen et al. & 0.179$\pm$0.029 & --- & ---\\
Feng et al. & 0.318$\pm$0.146 & 0.723$\pm$0.155 & 1.143$\pm$0.241\\
mmGhost & 0.066$\pm$0.043 & 0.081$\pm$0.053 & 0.091$\pm$0.064\\
\multicolumn{4}{@{}l}{\itshape Wall coverage (\%)}\\
Chen et al. & 56.6$\pm$11.5 & --- & ---\\
Feng et al. & 87.8$\pm$11.5 & 91.1$\pm$11.6 & 91.4$\pm$11.8\\
mmGhost & 81.7$\pm$14.6 & 89.7$\pm$12.7 & 89.8$\pm$13.5\\
\hline\end{tabular}
\par\smallskip\begin{minipage}{\columnwidth} Values are mean $\pm$ SD across layouts. Chen uses one person for map construction. On matched segments alone, three-target errors are 0.086\,m for both Feng and mmGhost. On all segments, mmGhost has lower error in 117 of 120 paired runs relative to Feng.\end{minipage}
\end{table}

We apply our implementations of Chen et al.~\cite{chen2023} and Feng et al.~\cite{feng2022,fengjoint} to each radar separately and overlay their maps. We use the reported parameters for Chen et al. (one moving person) and calibrate the unreported parameters of Feng et al. on our simulations: 0.4\,s blocks, range--Doppler clustering radius of 0.3 (at least two detections), Hough bins of 0.2 and $1^\circ$, equal-spacing tolerance $\gamma=0.2$, wall confirmation in three of five updates, and wall fusion across trackers within 0.3\,m and $10^\circ$. We retain these settings throughout. We evaluate maps in the common FoV, although the single-radar methods can also recover segments outside it.
Despite mean provisional pair precision of 71.4--74.6\%, mmGhost achieves mean reconstruction-to-wall distances below 0.10\,m and mean wall coverage of 81.7--89.8\% (Table~\ref{tab:s5-baselines}). With one person, mmGhost recovers more wall than Chen et al. with lower error. Feng et al. recover slightly more wall at each target count. With three people, both Feng et al. and mmGhost have a mean error of 0.086\,m on matched segments, but including all segments raises the errors to 1.143 and 0.091\,m, respectively. The difference is thus chiefly due to spurious reconstruction.

\subsection{Map-Aided Ghost Suppression}
\begin{table}[!t]
\centering
\caption{Cross-radar association with a learned map. All rows use MLA.}
\label{tab:s5-learned-map}
\footnotesize\setlength{\tabcolsep}{2.7pt}
\renewcommand{\arraystretch}{1.25}
\begin{tabular*}{\columnwidth}{@{\extracolsep{\fill}}llrrrr@{}}\hline
Targets & Map & P & R & F1 & GSR \\\hline
1 & None & 74.6$\pm$7.0 & 83.4$\pm$0.8 & 78.6$\pm$4.0 & 76.2$\pm$4.9 \\
 & Learned & 81.4$\pm$5.1 & 82.9$\pm$0.9 & 82.1$\pm$2.9 & 84.9$\pm$6.3 \\
 & True walls & 82.0$\pm$4.8 & 82.8$\pm$1.0 & 82.3$\pm$2.8 & 86.1$\pm$4.7 \\
\hline
2 & None & 73.2$\pm$8.3 & 82.8$\pm$1.2 & 77.5$\pm$4.9 & 73.8$\pm$4.2 \\
 & Learned & 80.8$\pm$5.9 & 82.2$\pm$1.3 & 81.5$\pm$3.6 & 85.1$\pm$4.2 \\
 & True walls & 80.8$\pm$5.9 & 82.2$\pm$1.4 & 81.4$\pm$3.6 & 85.3$\pm$3.6 \\
\hline
3 & None & 71.4$\pm$9.1 & 82.4$\pm$1.3 & 76.3$\pm$5.5 & 72.2$\pm$4.1 \\
 & Learned & 79.5$\pm$6.5 & 81.8$\pm$1.4 & 80.5$\pm$4.0 & 84.5$\pm$4.3 \\
 & True walls & 79.3$\pm$6.5 & 81.8$\pm$1.4 & 80.5$\pm$4.0 & 84.3$\pm$3.9 \\
\hline\end{tabular*}
\par\smallskip\begin{minipage}{\columnwidth}Values are percentages (mean $\pm$ SD across eight layouts). The learned map comes from another run at the same placement and target count. True walls provide a geometric reference. At each target count, GSR uses the same eligible ghosts for all rows, identified before screening.\end{minipage}
\end{table}

Even when ghost positions are consistent across radar views, a mapped wall between a radar and the apparent position provides evidence against the direct-path interpretation. For each run, we use a map learned from a different realization at the same radar placement and target count. Before rerunning MLA, we discard detections whose apparent direct paths cross a mapped segment at least 0.20\,m from both endpoints and whose apparent positions lie more than 0.30\,m beyond the wall line. We use the same populations of eligible ghosts and ground-truth direct-return pairs for scoring all three configurations, so that screening a direct return counts as a missed pair.

With three people, screening increases ghost suppression from 72.2\% to 84.5\% and pair precision from 71.4\% to 79.5\%, with recall falling only from 82.4\% to 81.8\% (Table~\ref{tab:s5-learned-map}). Pair F1 increases from 76.3\% to 80.5\%, matching that obtained with the true walls to the reported precision. In contrast, the 1.0\,m Euclidean gate achieves similar ghost suppression (84.3\%) but recovers only 68.6\% of true pairs. The learned maps cover a median of just 22.8\,m of the room's 42\,m of wall, yet improve pair precision, F1 and ghost suppression over map-free MLA in all 120 paired runs.

\section{Experimental Validation}
\label{sec:experiments}
We evaluate reflector reconstruction and illustrate ghost suppression at two indoor sites under different radar placements and single- and multiperson motion. Of particular interest is the ability to exploit multipath when some returns are too weak to detect or are removed by zero-Doppler filtering.

\begin{figure}[!b]
\centering
\includegraphics[width=\columnwidth]{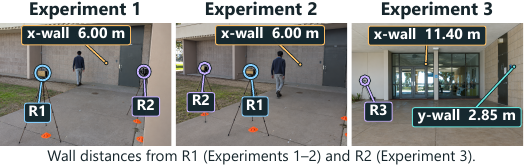}
\caption{Experimental configurations. Experiments~1 and~2 use the same site with different placements of $R_2$. The side wall at $y=2.72\,\mathrm{m}$ lies outside these photographs. Experiment~3 uses three radars at a second site.}
\label{fig:exp-setups}
\end{figure}

\subsection{Experimental Setup}
\label{subsec:experiments-testbed-and-measurement-procedure}
\label{subsec:experiments-experimental-scenarios-and-ground-truth}
We use synchronized 76\,GHz AWR2243BOOST radars from the NetRadar testbed~\cite{netradar2026}, with poses calibrated using observations of moving volunteers~\cite{10942741,mmsnap}. All volunteers provided informed consent prior to participation. Range--Doppler FFTs, ordered-statistic CFAR detection, azimuth FFT and DBSCAN yield detection clusters, whose centroids provide the range, spatial frequency and Doppler estimates used in our framework. We suppress the static background and discard the zero-Doppler bin. Reference walls are measured with a tape and verified with an Intel RealSense D435i depth camera.

Experiments~1 and~2 use two radars at the same site with different placements of $R_2$ (Fig.~\ref{fig:exp-setups}). One person walks straight for 600 frames and then freely for 600 or 501 frames, respectively, at 150\,ms per frame. Experiment~3 uses three radars at a second site, with 2,048 frames of free single-person motion followed by 8,680 frames of multi-person motion at 50\,ms per frame. During the latter part, the number of moving people is not prescribed and varies from two to five. We concatenate the two parts of each recording and append residual frames to the last window. Since target inference is framewise, the frame period need not be the same across experiments. However, a nominal observation window contains 300 frames in Experiments~1 and~2 and 1,000 in Experiment~3 (Table~\ref{tab:framework-parameters}). The frame period can thus affect the accumulation of hypotheses required for reflector identification.

\subsection{Ghost Suppression}
\label{subsec:experiments-target-inference-and-ghost-suppression}
\begin{figure}[!t]
\centering\includegraphics[width=\columnwidth]{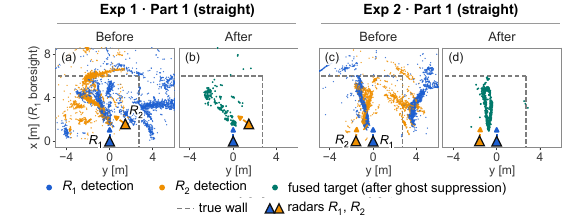}
\caption{Observed detection positions from both radars and fused positions after map-free MLA during straight walks in Experiments~1 and~2. Dashed lines indicate reference walls; the vertical $x$-axis follows $R_1$'s boresight.}
\label{fig:exp-ghost-suppression}
\end{figure}
\begin{figure*}[!b]
\centering
\includegraphics[width=\linewidth]
{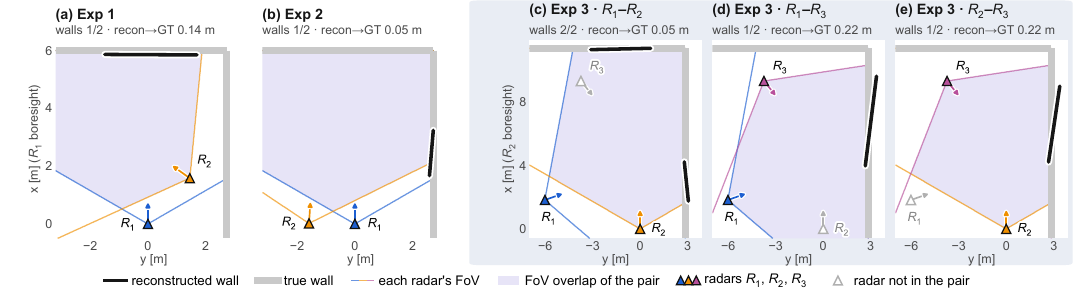}
\caption{Reconstructed segments and measured walls. Panels (a)--(b)
show Experiments~1 and~2 in $R_1$'s frame. Panels (c)--(e) show
the three radar pairs in Experiment~3 in $R_2$'s frame. Each panel
reports the wall count and mean reconstruction-to-wall distance
within that pair's FoV overlap.}
\label{fig:exp-reconstruction}
\end{figure*}
In both radar configurations, many detections behind the measured walls disappear after MLA, and the target trajectories become clearer (Fig.~\ref{fig:exp-ghost-suppression}). In the absence of independently measured target trajectories, we cannot quantify ghost suppression or target retention. We can, however, assess whether the provisional target states and candidate ghosts provide sufficient information to reconstruct the independently measured walls.

\subsection{Collaborative Reflector Mapping}
\label{subsec:experiments-baselines}
\label{subsec:experiments-reflector-mapping-across-scenes-and-radar-configurations}
At the first site, we recover part of the wall facing $R_1$ in Experiment~1 and part of the side wall in Experiment~2 (Fig.~\ref{fig:exp-reconstruction}(a)--(b)). At the second site, we evaluate each of the three radar pairs separately and combine their reconstructed maps in $R_2$'s frame. The $R_1$--$R_2$ pair recovers portions of both walls, while the pairs involving $R_3$ extend coverage along the $y$-wall (Fig.~\ref{fig:exp-reconstruction}(c)--(e)).
Table~\ref{tab:exp-baselines} compares our implementations of Chen et al.~\cite{chen2023} (single-person experiments) and Feng et al.~\cite{feng2022,fengjoint} with mmGhost on the same detections, retaining the simulation baseline settings. We use the same error and coverage measures as in simulation, reporting coverage in metres and excluding segments passing within 0.20\,m of a radar. For Experiment~3, we evaluate the combined maps over the region covered by at least two radars. In Experiment~1, mmGhost and Feng et al. locate the wall with similar mean errors, but mmGhost recovers more of it. In Experiment~2, mmGhost and Chen et al. recover almost the same length of the side wall, with mmGhost having a smaller mean error.
\begin{table}[!t]
\centering
\caption{Mean reconstruction-to-wall distance (error) and recovered wall length (coverage) in the FoV overlap, both in metres.}
\label{tab:exp-baselines}
\footnotesize
\setlength{\tabcolsep}{2.6pt}\renewcommand{\arraystretch}{1.6}
\begin{tabular*}{\linewidth}{@{\extracolsep{\fill}}lrrrrrr@{}}
\toprule
 & \multicolumn{2}{c}{Exp.~1} & \multicolumn{2}{c}{Exp.~2} & \multicolumn{2}{c}{Exp.~3}\\
\cmidrule(lr){2-3}\cmidrule(lr){4-5}\cmidrule(l){6-7}
Method & Error & Cov. & Error & Cov. & Error & Cov.\\
\midrule
Chen et al. & 0.197 & 3.00 & 0.171 & \textbf{1.10} & --- & ---\\
Feng et al. & 0.151 & 2.40 & 0.158 & 0.60 & 0.192 & 6.35\\
mmGhost & \textbf{0.141} & \textbf{3.20} & \textbf{0.053} & 1.05 & \textbf{0.157} & \textbf{11.65}\\
\bottomrule
\end{tabular*}
\end{table}
\begin{figure}[!t]
\centering
\includegraphics[width=\linewidth]{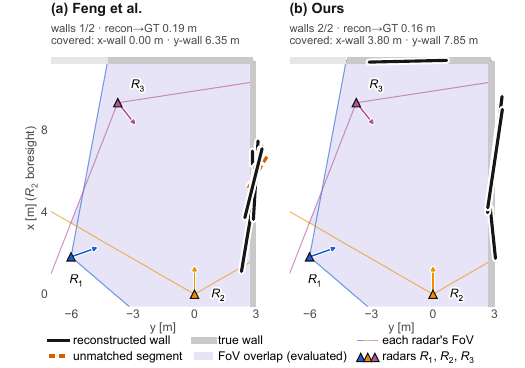}
\caption{Experiment~3. Both methods recover part of the $y$-wall. The additional segment across the top of our map lies on the $x$-wall facing $R_2$. Dashed orange segments match neither reference wall.}
\label{fig:exp3-feng-ours}
\end{figure}
\textit{Recovering a wall from an incomplete multipath family:} Consider a person between $R_2$ and the $x$-wall in Experiment~3, walking toward the wall along the perpendicular from the radar. A step lengthens the radar--person leg by the same amount that it shortens the person--wall leg. These changes cancel for WT and TW, giving zero Doppler. The WTW path traverses the shrinking person--wall gap twice and thus retains a Doppler shift. Consequently, the zero-Doppler filter can remove first-order returns even when the second-order return is detectable.

For the 13,409 fitted target states in $R_2$'s FoV that admit an $x$-wall reflection, the predicted Doppler falls in the discarded bin for 48\% of first-order paths and 3\% of second-order paths. Of $R_2$'s Stage~1 hypotheses with reflection points within 0.35\,m of this wall, 94\% are assigned to WTW. Feng et al. seek a direct return and both reflection orders within a short block, whereas mmGhost can exploit individual WTW returns using the target state inferred from two direct views.

In Experiment~3, mmGhost recovers 11.65\,m of wall compared with 6.35\,m for Feng et al.; of the additional 5.30\,m, 3.80\,m lies on the $x$-wall missed by Feng et al. and 1.50\,m extends the $y$-wall (Fig.~\ref{fig:exp3-feng-ours}). The main benefit is the recovery of a second wall rather than a large reduction in mean reconstruction error.

\subsection{Reliability of Reflector Reconstruction}
\label{subsec:experiments-temporal-confirmation-and-refinement}
\label{subsec:experiments-geometric-observability-and-practical-implications}
\label{subsec:experiments-computational-and-practical-performance}
As in simulation, pooled processing can reinforce incorrect hypotheses: it yields two, three and eleven spurious segments in the evaluation regions of Experiments~1--3, respectively, whereas all reported segments match reference walls with the nominal observation windows. In Experiment~2, window-based processing also recovers 1.05\,m of the side wall missed by pooled processing. In Experiment~3, pooling recovers more wall (13.10 versus 11.65\,m) but increases mean error from 0.157 to 1.401\,m. Window duration must balance the accumulation of reflection evidence against opportunities for confirmation across separate windows. These results suggest that the provisional target states and candidate ghosts together provide sufficient information to reconstruct portions of the measured walls, even with incomplete multipath observations.

\section{Discussion and Conclusions} \label{sec:discussion_conclusions}

Our results illustrate the utility of exploiting different forms of diversity for different aspects of a complex inference problem. Spatial diversity provides estimates of target states that enable us to extract information from individual multipath returns, while temporal diversity enables us to learn reflector geometry despite ambiguities in the interpretation of these returns. Decomposing an otherwise formidable joint inference problem into multiple stages gives us the flexibility to decide which ambiguities need to be resolved and at what stage. For example, we embark on reflector inference based on a provisional and imperfect distinction between targets and ghosts, and defer the choice among competing interpretations of multipath returns until evidence regarding reflector geometry has been accumulated across frames. Furthermore, some ambiguities need not be resolved at all: as our results demonstrate, accurate inference of reflector geometry is possible even when the interpretation of individual multipath returns is incorrect. The inferred geometry, even if incomplete, can in turn help resolve ambiguities in target identification. Thus, in designing intermediate stages of inference, we can focus on preserving information relevant to the ultimate inference objective rather than resolving all ambiguities.

Beyond inference algorithms, there are broader questions regarding the design and operation of collaborative radar networks. What a radar network can learn about reflector geometry depends on both radar placement and target motion. For example, for WT paths associated with a target moving along a line through the observing radar, a reflector and its mirror image about this line can yield identical measurements, even in the absence of measurement errors. Furthermore, radar placements that provide good common target coverage and well-conditioned velocity estimates need not provide complementary observations of reflectors. The criteria for radar placement thus depend not only on the sensing tasks of interest but also on what we wish to learn about the propagation environment.

A related question is how much environmental knowledge we need and in what form. While a partial reflector map can provide evidence against direct-path interpretations of radar measurements, it cannot establish that an apparent direct path is unobstructed, since the path may intersect a reflector that has not been reconstructed.  Inferring the absence as well as the presence of reflectors requires accounting for the \emph{opportunities} for observing multipath and the associated detection probabilities, in addition to exploiting the multipath actually observed. 

The inferred reflector geometry can also enable ``relocalization'' of an opportunistically deployed radar network with respect to an existing floor plan, thereby enabling inference in ``global'' coordinates. While matching a single reconstructed segment to a known wall can leave a translational ambiguity along the wall, observations of nonparallel walls can help resolve this ambiguity. Coarse priors on node locations can complement such geometric information, both in associating segments with walls in the floor plan and in estimating the global poses of network nodes. Thus, in developing network deployment guidelines for facilitating relocalization with a given level of prior knowledge, the diversity of reflector orientations that can be inferred collectively by different radar pairs may be more important than the extent of coverage of individual reflectors.

\IEEEtriggeratref{17}

\end{document}